# Simulations of Vapor–Liquid and Adsorption Equilibria using Machine Learned Interatomic Potentials

Aditya Karande, Ping Yang, Peng Bai*

*Department of Chemical and Biomolecular Engineering,*
*University of Massachusetts Amherst Amherst, MA 01003, USA*

*** Corresponding author:** pengbai@umass.edu

## Abstract

Foundation machine-learned interatomic potentials (MLIPs), trained on large first-principles (FP) datasets, are often described as enabling near-FP accuracy at a fraction of their computational cost. While modern MLIPs have clustered on standard benchmarks of FP energies and forces, their performance has not been systematically demonstrated on thermophysical properties such as phase and adsorption equilibria, which are known to be sensitive to small errors in the potential. Here, we report the vapor–liquid coexistence curves of methane and water and the isotherms of water adsorption in a flexible, all-silica MFI zeolite calculated with Gibbs ensemble and grand canonical Monte Carlo simulations for various variants of the MACE and DeepMD MLIPs. MACE-OFF-24, which was trained to the ωB97M-D3(BJ) level of theory using a subset of the SPICE2 dataset, predicts the critical temperatures of methane and water within 20 K but overestimates their critical densities by more than 20%. DPA-2.4-7M predicts a critical temperature nearly 100 K too low for methane (using the SPICE2 head) and 70 K too high for water (using the H2O_PD head trained using the SCAN density functional). Similarly, the adsorption isotherms of water in MFI are shifted to higher fugacities by about two orders of magnitude for MACE-MH-1 and DPA-2.4-7M (both trained on the OMat24 dataset) and to lower fugacities by a factor of 3 – 4 for MACE-MH-1 (trained on the MatPES $r^2$SCAN crystal dataset). Dispersion corrections shift the pore-filling step to pressures lower than experiments by 1 – 2 orders of magnitude and saturation loadings about 50% too high. These results highlight the importance of accurate dispersive and other long-range interactions in reproducing phase equilibria properties and point to directions of improvement for future MLIP development.

## Introduction

Molecular simulations have long been used with molecular mechanics force fields to gain atomistic understanding of macroscopic phenomena such as adsorption and phase coexistence.[1] Conventional force fields use a fixed bonding topology with point charges, making them inadequate for systems involving reaction, charge transfer, or many-body interactions. Reactive (e.g., ReaxFF[2]) and polarizable force fields address some of these limitations, but they require extensive system-specific parametrization, resulting in their limited transferability.[3–5] Quantum mechanical methods such as density functional theory (DFT) calculate energies and forces from first principles intrinsically capturing these effects, but their higher computational costs limit them to smaller systems. Recently, machine-learned interatomic potentials (MLIPs) trained on ab initio energies and forces have emerged as a cheaper alternative while retaining near-DFT accuracy.[6–12] The development of universal MLIPs pretrained on large-scale datasets such as MPtrj,[13] OMat24,[14] Alexandria,[15] and OMol25[16] comprising millions of DFT calculations has enabled molecular simulations across the periodic table. However, systematic evaluations of the accuracy of these models for macroscopic properties remain scarce.

Current model validation mostly comprises single-point benchmarks against DFT reference values on held-out datasets, a strategy that can inherit the inaccuracies intrinsic to the exchange-correlation functional.[17,18] For example, first-principles vapor–liquid equilibrium (VLE) simulations of water with the PBE and BLYP functionals predict the critical temperatures of water to be 700 K and 550 K respectively, against the experimental value of 647 K.[19,20] Recent studies have therefore assessed MLIPs on their ability to reproduce bulk properties such as liquid densities, radial distribution functions (RDFs), and heats of vaporization using molecular dynamics (MD) simulations in a single phase consisting of a fixed number of molecules.[21–23] A more stringent assessment is the prediction of thermodynamic coexistence properties such as adsorption and vapor–liquid equilibria, as they require a balanced accuracy of enthalpic interactions and entropic effects over a wide range of thermophysical conditions.[24] Even minor errors in the interatomic potential can amplify to yield large offsets in the critical properties, coexisting densities, and equilibrium loadings. These effects were recently reported by Sanchez-Burgos et al., who observed a 40 K temperature shift compared with experiments in the vapor–liquid coexistence curve predicted by SCAN trained Deep Potential MLIP using direct coexistence MD simulations.[25]

Unlike MD simulations, which contain an explicit vapor–liquid interface and require large systems, Monte Carlo (MC) simulations in the Gibbs (GEMC)[26] and grand canonical (GCMC)[1] ensembles compute phase equilibria without any interface. However, advanced MC sampling techniques such as configurational-bias Monte Carlo (CBMC)[27] and fractional component Monte Carlo[28] were designed for molecular-mechanics force fields and cannot be utilized directly with MLIPs as they lack well-defined energy for partial molecules.[29] Recent studies have developed in-house MC codes along with LAMMPS[30] to perform adsorption simulations[31–33] and ASE-based[34] Python packages such as ASE-MC,[29] HULU,[35] MLIP-MC,[36] and FLAMES[37] to perform GCMC simulations directly with MLIPs. However, the existing studies so far utilized either unbiased or cavity-biased insertions and were thus limited to small and near-spherical molecules. Their efficiency will degrade for molecules possessing significant orientational or conformational degrees of freedom.[38] Presampling schemes address this challenge by proposing trial moves with an inexpensive classical force field, potentially using advanced sampling algorithms, and then correcting the proposal bias in the acceptance criteria according to the Metropolis–Hastings algorithm,[39] thus sampling the target potential energy surface exactly.[40,41] Such schemes were originally developed to make first-principles Monte Carlo (FP-MC) simulations computationally feasible. FP-MC has since been applied in the Gibbs ensemble to the VLE of water,[19,20] $CO_2$ and $SO_2$;[42] sorption equilibria in ionic liquids[43] and Mg-MOF-74;[44] and reaction equilibria of $N_2/O_2$ mixtures[45] and $H_2S/CO_2$ in zeolite beta.[46] More recently, Bai et al. extended this presampling scheme with a parallelization algorithm to study water adsorption in H-ZSM-5 zeolite using the grand canonical ensemble.[47]

In this work, we performed GEMC and GCMC simulations with MLIPs using the presampling technique. First, the method and our implementation were validated using mismatched classical force fields. The vapor–liquid phase equilibria of methane and water were then calculated using the MACE-OFF-24 and DPA-2.4-7M MLIPs. Finally, water adsorption isotherms in a flexible, all-silica MFI zeolite (silicalite-1) were simulated using the MACE-MH-1 and DPA-2.4-7M MLIPs.

## Methods

### *Presampling Scheme*

Advanced sampling techniques (e.g., CBMC[48] or continuous fractional component Monte Carlo[28]) exploit the per-fragment or per-molecule energy decomposition property of classical force fields to achieve efficient particle insertion. However, DFT-referenced machine learned interatomic potentials lack a well-defined energy for partially grown molecules, rendering the conventional approach inapplicable.[29] First-Principles Monte Carlo (FP-MC) simulations employ classical force field (FF) as a surrogate potential to propose physically reasonable trial configurations while the final acceptance criterion is evaluated based on the difference between DFT and FF energies according to the Metropolis–Hastings algorithm.[39–41] In this study, we implement this scheme to perform MC simulations with MLIPs where the detailed balance and overall acceptance criterion are given as follows

$$\rho(o) \cdot \alpha(o \to n) \cdot \mathrm{acc}(o \to n) = \rho(n) \cdot \alpha(n \to o) \cdot \mathrm{acc}(n \to o) \tag{1}$$

$$\frac{\mathrm{acc}(o \to n)}{\mathrm{acc}(n \to o)} = \frac{\rho(n)}{\rho(o)} \cdot \frac{\alpha(n \to o)}{\alpha(o \to n)} = \exp[-\beta(\Delta U^{\mathrm{MLIP}} - \Delta U^{\mathrm{FF}})] \tag{2}$$

where $\rho(o)$, $\alpha(o \to n)$, $\mathrm{acc}(o \to n)$ are the phase space density of the MLIP potential, the proposal probability, and the acceptance probability, respectively, with $o$ and $n$ indicating the current and new configurations. $\beta = 1/k_{\mathrm{B}}T$ is the inverse temperature and $U^{\mathrm{MLIP}}$ and $U^{\mathrm{FF}}$ are the energies of MLIP and surrogate force field. In GCMC, the MLIP energy needs to be shifted by subtracting the ground-state energy of an isolated molecule so that its reference state and that of the surrogate force field are aligned (i.e., $U^{\mathrm{MLIP}} = U^{\mathrm{FF}} = 0$ for ideal gases). The intramolecular part of the chemical potential, $\mu/k_{\mathrm{B}} = T \ln\{\Lambda^3 \, \rho / \int \mathrm{d}\mathbf{s}_i \exp[-\beta U^{\mathrm{intra}}(\mathbf{s}_i)]\}$, was computed using the Widom insertion technique with CBMC sampling[49] for a single molecule at the target temperature. Here, the bonded parameters (bond stretching and angle bending) were fitted to the MLIPs using harmonic potentials (Table 1).

### *Potentials*

The VLE curves for methane and water were calculated with MACE-OFF-24[22] and DPA-2.4-7M,[50] the latter using the SPICE2 and H2O_PD heads, respectively. The adsorption of water in the all-silica MFI zeolite was simulated using MACE-MH-1[51] (omat_pbe and r2scan heads) and DPA-2.4-7M (OMAT24 head) models. Both architectures have a 6 Å cutoff radius. The model heads were chosen based on the overlap between training data and our target system. MACE-OFF-24 is a short-range model trained on a subset (limited to 10 elements: H, C, N, O, P, S, Cl, Br, I, and F) of the SPICE2[52] dataset, which was computed using the ωB97M-D3(BJ) DFT functional. DPA-2.4-7M, a model with the DPA-2 architecture, was pretrained jointly on 31 different datasets computed at different levels of theory, covering organic molecules, water, inorganic crystals, catalytic surfaces, and porous frameworks. All the heads share the same descriptor and choosing a head sets the dataset and the level of theory. The DPA-2.4-7M SPICE2 head includes the full SPICE2 data set along with charged species and extra elements (Li, Na, Mg, Ca, and K) as compared to MACE-OFF-24. The DPA-2.4-7M H2O_PD head was trained on configurations from liquid water and all known ice phases computed with the SCAN functional covering temperatures and pressures up to 2400 K and 50 GPa respectively, although vapor-phase snapshots were absent from the training data.[53] The DPA-2.4-7M OMAT24 head was trained on the OMat24[14] dataset consisting of 100 million non-equilibrium configurations of inorganic bulk crystals using PBE and PBE+U functionals. The multi-head MACE-MH-1 foundation model was pretrained on the same OMat24 dataset and then finetuned simultaneously on several datasets to generate six model heads.[51] The omat_pbe (PBE/PBE+U) and r2scan ($r^2$SCAN meta-GGA) heads were finetuned on the materials data (OMat24) and 400,000 inorganic crystals (MatPES $r^2$SCAN[54]), respectively. Each head was run with and without DFT-D3(BJ) corrections added on the fly using NVIDIA ALCHEMI Toolkit-Ops (v0.5.0). Presampling force field utilizes SPC/E[55], OPLS-AA[56], and TraPPE-zeo[57] non-bonded interactions for water, methane and MFI respectively (Table 2) while the bonded parameters were fitted to the target MLIPs as harmonic potentials. For DPA-2.4-7M (SPICE2), OPLS-AA differed significantly, making swap moves highly inefficient. Therefore, the non-bonded parameters were refitted to MLIP energies and the combined bonded and non-bonded energy scaled to reduce by a factor of 0.7, which was observed, interestingly, to further improve the swap acceptance.

### *Simulation Details*

The vapor–liquid coexistence curves of water and methane were computed using NVT-GEMC simulations. The water system consisted of 512 molecules and was simulated from 350 to 620 K with MACE-OFF-24 and from 450 to 680 K with DPA-2.4-7M (H2O_PD). Methane simulations used 300 molecules and were performed from 120 to 170 K with MACE-OFF-24 and from 60 to 90 K with DPA-2.4-7M (SPICE2). For both systems, the liquid and vapor boxes were initialized at the experimental coexistence densities from the National Institute of Standards and Technology (NIST) database.[58] All simulations were equilibrated for $5 \times 10^5$ steps followed by up to $7 \times 10^5$ production steps to compute the ensemble-averaged densities and pressures. Each MC step consisted of a single hybrid Monte Carlo (HMC)[59] move (15 MD steps of 0.5–1 fs per step, depending on the system), a volume move, or an inter-box particle swap move. The critical temperature $T_{\mathrm{C}}$ was estimated from the density scaling law, the critical density $\rho_{\mathrm{C}}$ from the law of rectilinear diameters, and the critical pressure from the Clausius–Clapeyron equation:

$$\rho_{\mathrm{l}} - \rho_{\mathrm{g}} = B(T - T_{\mathrm{C}})^{\beta} \tag{3}$$

$$\frac{\rho_{\mathrm{l}} + \rho_{\mathrm{g}}}{2} = \rho_{\mathrm{C}} + A(T - T_{\mathrm{C}}) \tag{4}$$

$$\ln(P) = C + \frac{C'}{T} \tag{5}$$

where $\rho_l$ and $\rho_g$ are the liquid and vapor densities, $T$ and $P$ are the temperature and pressure, respectively, and $A$, $B$, $C$, and $C'$ are fitting constants, and $\beta = 0.326$ is the critical exponent.

Water adsorption isotherms in the all-silica MFI zeolite were computed using GCMC simulations with DPA-2.4-7M (OMAT24 head) and MACE-MH-1 (omat_pbe and r2scan heads). The system consisted of a single MFI unit cell[60] ($Si_{96}O_{192}$) with dimensions of 20.022 × 19.899 × 13.383 Å. The zeolite framework was kept flexible throughout the simulations to fully sample the host-guest interactions over the MLIP potential energy surface. Simulations were performed at 300 K over a fugacity range of $10–10^7$ Pa. Each MC step was either an HMC move (8 MD steps of 1 fs per step) or an insertion/deletion move, and the fraction of insertion/deletion moves was increased at high loadings, where their acceptance rate is low. Simulations were run for at least $2 \times 10^5$ steps.

The simulations were performed using the MCCCS software package[61] as the force field presampler and MLIPs with wrappers over the corresponding ASE calculators. HMC and volume moves are evaluated solely with MLIP. Four independent runs were performed to estimate the statistical uncertainty, which was used to set the simulation length.

Table 1: Harmonic bonded parameters fitted to all used foundation models

| Foundation Model | Angle/Bond | $k$ (K) | $r_0$ (Å) or $\theta_0$ (deg) |
| --- | --- | --- | --- |
| MACE-OFF-24 | C–H | 387226.6 | 1.08654 |
| | H–C–H | 38345.0 | 109.4712 |
| DPA-2.4-7M (SPICE2) | C–H | 394760.0 | 1.08670 |
| | H–C–H | 37755.2 | 109.4712 |
| MACE-OFF-24 | O–H | 609786.8 | 0.95871 |
| | H–O–H | 48478.6 | 104.9759 |
| DPA-2.4-7M (H2O_PD) | O–H | 601953.8 | 0.96006 |
| | H–O–H | 49809.2 | 104.4245 |
| MACE-MH-1 (r2scan) | O–H | 602914.2 | 0.96325 |
| | H–O–H | 47851.6 | 105.1111 |
| MACE-MH-1 (r2scan+D3) | O–H | 602908.4 | 0.96325 |
| | H–O–H | 47851.8 | 105.1110 |
| MACE-MH-1 (omat_pbe) | O–H | 566956.6 | 0.97177 |
| | H–O–H | 47083.6 | 104.5647 |
| MACE-MH-1 (omat_pbe+D3) | O–H | 566933.4 | 0.97177 |
| | H–O–H | 47085.0 | 104.5638 |
| DPA-2.4-7M (OMAT24) | O–H | 566722.2 | 0.97478 |
| | H–O–H | 48889.0 | 102.9306 |
| DPA-2.4-7M (OMAT+D3) | O–H | 566686.0 | 0.97478 |
| | H–O–H | 48889.8 | 102.9298 |

Table 2: Non-bonded interaction parameters for methane, water, and the zeolite.

| | $\varepsilon$ (K) | $\sigma$ (Å) | $q$ ($\lvert e \rvert$) |
| --- | --- | --- | --- |
| C_$CH_4$ | 33.2 | 3.5 | –0.24 |
| H_$CH_4$ | 15.1 | 2.5 | 0.06 |
| H_$H_2O$ | 0 | 0 | 0.4238 |
| O_$H_2O$ | 78.1958 | 3.1655 | –0.8476 |
| Si_MFI | 22.0 | 2.3 | 1.5 |
| O_MFI | 53.0 | 3.3 | –0.75 |

# Results

## *Validation of the Presampling Method and Implementation*

The presampling scheme is mathematically rigorous. The pool-based algorithm used in our FP-GCMC study was validated on a 1D harmonic oscillator.[47] Here, we further validate the implementation that integrates MCCCS presampling engine and an ASE calculator by performing simulations with deliberately mismatched potentials between the surrogate and target potentials. We used argon as the surrogate potential, evaluated in MCCCS, and TraPPE-UA methane[62] as the target potential, evaluated through an in-house ASE-based LAMMPS calculator. The resulting vapor–liquid coexistence curves and Clausius–Clapeyron plots are shown in Figure 1. Both the coexistence densities and the critical properties ($T_C = 191.6$ K, $\rho_C = 0.1626$ g cm$^{-3}$, $P_C = 4.56$ MPa) of methane are within statistical uncertainties of the literature values.[62] Similarly, we computed the adsorption of methane in all-silica MFI (TraPPE-zeo[57]) with the same mismatched argon parameters as the surrogate potential. Figure 1c compares the resulting methane adsorption isotherm at 277 K with that of standard GCMC simulations computed using the same forcefield parameters, and the two isotherms are statistically indistinguishable. These two tests demonstrate that presampling introduces no bias in the sampled target distribution.

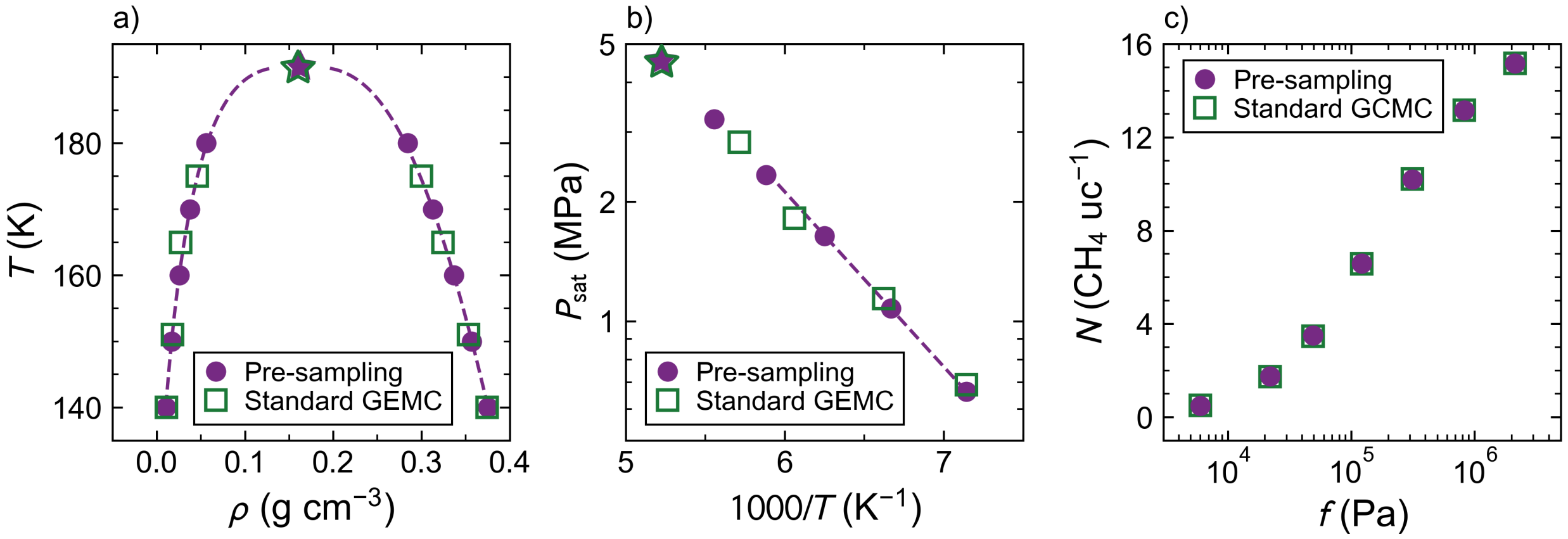

Figure 1: Validation of the presampling scheme (circles) against standard GEMC/GCMC simulations (squares), using argon as the surrogate potential and TraPPE-UA methane as the target potential. (a) Vapor–liquid coexistence curves, (b) Clausius–Clapeyron plots of the saturated vapor pressure as a function of the inverse temperature, and (c) adsorption isotherms in MFI at $T = 277$ K.

## *Methane VLE*

Methane is a natural first test case because it is a well-studied, nonpolar, nearly spherical molecule without strong directional interactions. Figure 2 compares the VLE of methane computed using GEMC simulations with MACE-OFF-24 and DPA-2.4-7M (SPICE2 head) against experimental data. Table 3 lists the critical properties ($T_C$, $\rho_C$, and $P_C$) for both models, determined using the scaling law and the law of rectilinear diameters (Equations 3–5). MACE-OFF-24 predicts $T_C$ = 185.9 K, slightly below the experimental value of 190.56 K,[58] but overpredicts $\rho_C$ and $P_C$ by more than 20%. The saturated liquid density is similarly overestimated by about 20% across the temperature range, whereas the vapor density is underpredicted at lower temperatures and

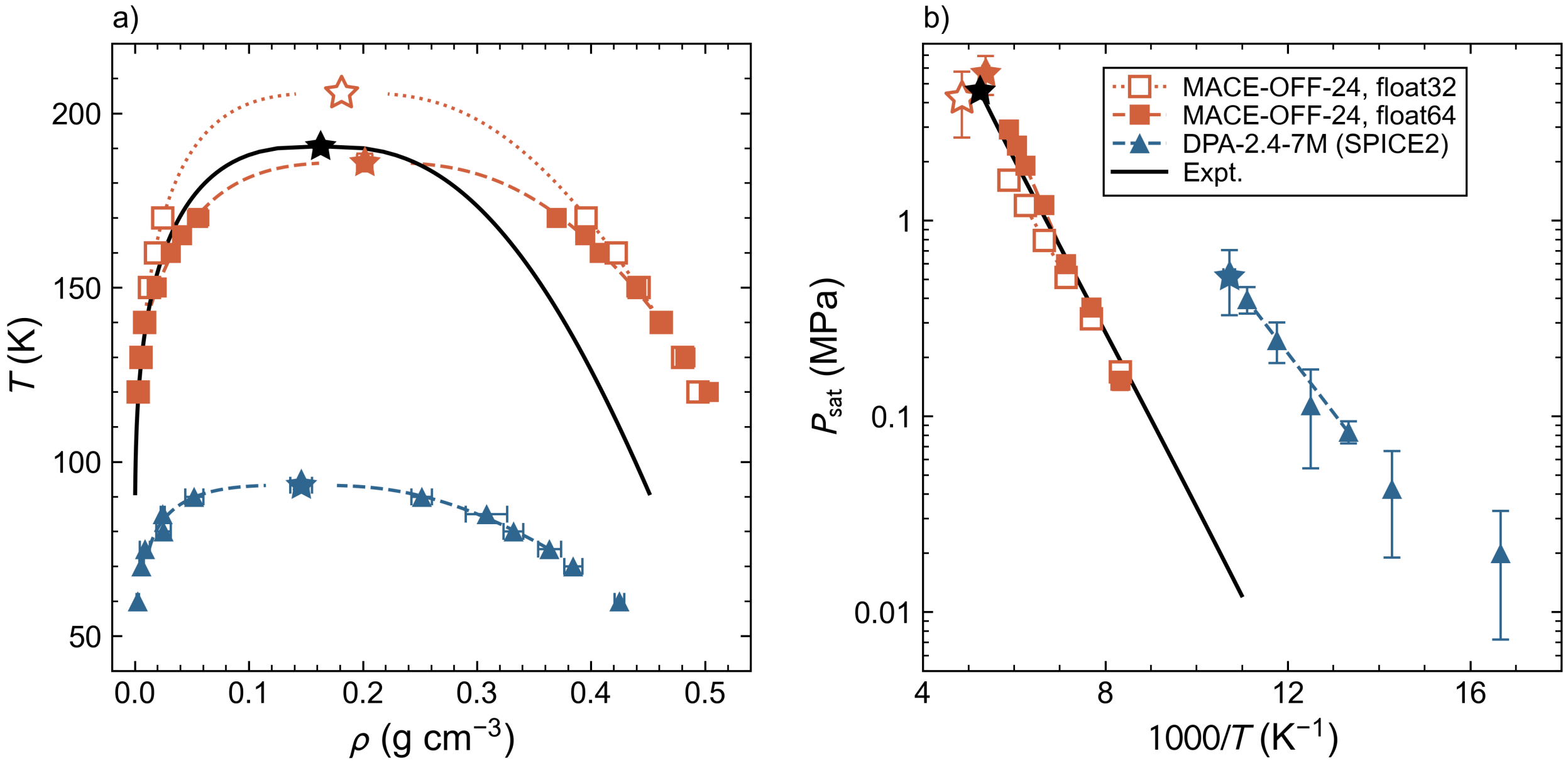

Figure 2: Vapor–liquid equilibria of methane computed using GEMC simulations with MACE-OFF-24 float32 (open squares), MACE-OFF-24 float64 (filled squares), and DPA-2.4-7M (SPICE2 head; up triangles) compared with experimental data from NIST (black solid lines). (a) Vapor–liquid coexistence curves and (b) Clausius–Clapeyron plots of the saturated vapor pressure as a function of inverse temperature. Dashed lines are fits to the scaling law and the law of rectilinear diameters and stars represent the critical points.

overpredicted at higher temperatures, consistent with the slightly steeper slope of the Clausius–Clapeyron plot (Figure 2b). In contrast, DPA-2.4-7M predicts $T_C$ = 93.3 K, and its entire coexistence curve is shifted to temperatures nearly 100 K lower. The simulation data cannot be directly compared to experiments as part of the coexistence curve lies under the experimental triple point of methane (90.7 K) where no stable liquid exists. Moreover, the critical pressure is underestimated by a factor of 9, though the estimated critical density is unexpectedly close to the experimental value. To assess the liquid structure, Figure 3a and b compare the C–C RDFs and the corresponding number integrals (additional RDFs can be found in Figure S1). Here, MACE-OFF-24 shows a first peak at about $r$ = 3.9 Å, which decreases from a peak height of 2.71 at $T$ = 120 K to 2.23 at 170 K, while the first peak of DPA-2.4-7M splits into two, with a peak height of 3.17–3.88 at $r$ = 3.75 and 3.95 Å. DPA-2.4-7M also exhibits a broad, split second peak, suggesting two slightly different configurations that are local minima, likely unexpected compared to the DFT training data. Integrating to the first minimum, DPA-2.4-7M yields a lower coordination number

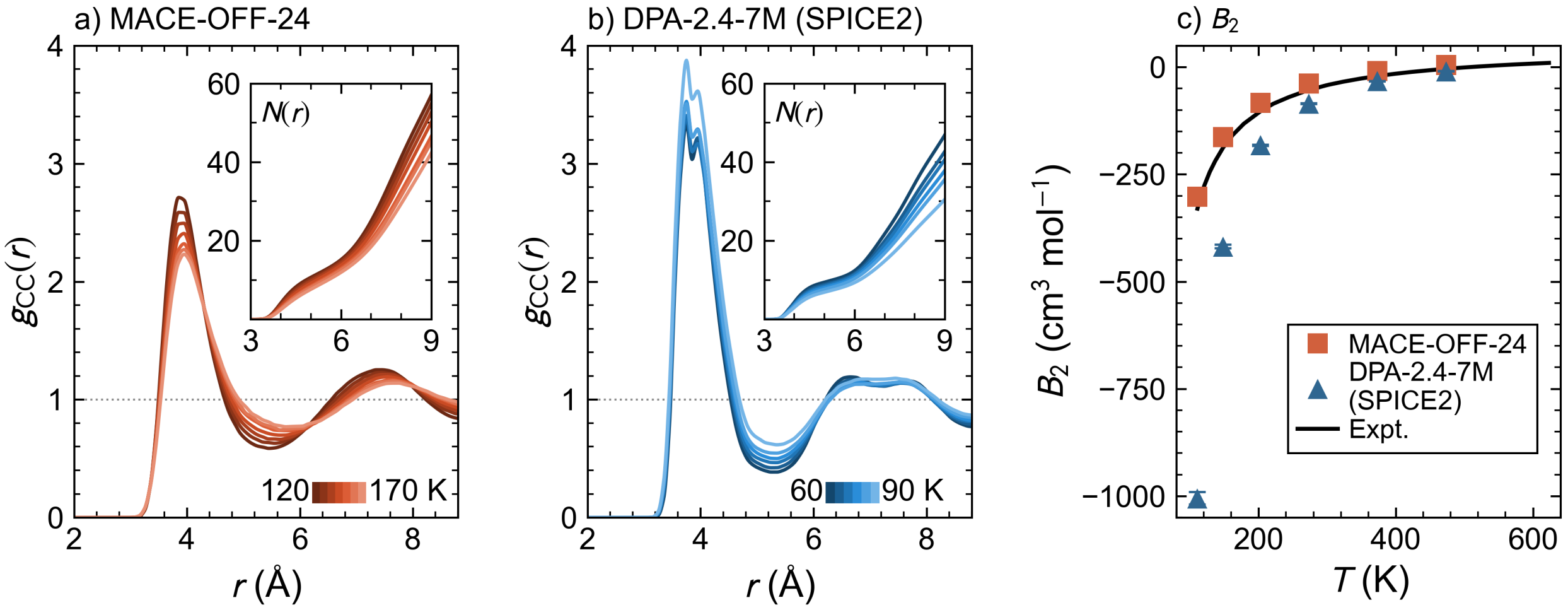

Figure 3: Liquid structure and second virial coefficient (B2) of methane. (a) and (b) C–C RDFs for MACE-OFF-24 (120–170 K) and DPA-2.4-7M (SPICE2 head, 60–90 K). The insets show the corresponding number integrals. (c) B2 values of both models compared to experiments of Byrne et al. 1968[64] and Douslin et al. 1964.[65]

than MACE-OFF-24 across the simulated temperature ranges, indicating a less densely packed liquid.

The non-smooth potential-energy surface can also be seen in the distance-dependent interaction energies for various dimer orientations presented in Figure 4a and Figure S2. Interestingly, the dimer interaction energies are much stronger for DPA-2.4-7M than for MACE-OFF-24, by up to 3 kJ/mol for the face-face and edge-edge configurations. This is also reflected in the comparison of the pair interaction energy error, shown in Figure 4b, for the 3315 methane dimers in the DES370K dataset[63] relative to the target level of theory, ωB97M-D3(BJ). MACE-OFF-24 closely reproduces these energies, whereas DPA-2.4-7M is more attractive below 4.75 Å and is weaker beyond 5 Å. Thus, the DPA-2.4-7M error is due to the model training rather than inherited from the target level of theory. Correspondingly, DPA-2.4-7M display more negative second virial coefficients than MACE-OFF-24, the latter in good agreement with experiments (Figure 3c), which in principle should increase $T_C$ of DPA-2.4-7M. Yet the predicted $T_C$ is far below the experimental value, suggesting errors in either the repulsive component or many-body energy contributions. We therefore compared the intermolecular energies predicted by both models for identical configurations sampled from the simulations (Figure 4c). DPA is more cohesive than MACE-OFF in vapor phase whereas less cohesive in the liquid phase, consistent with more negative second virial coefficients and less favorable many-body interactions.

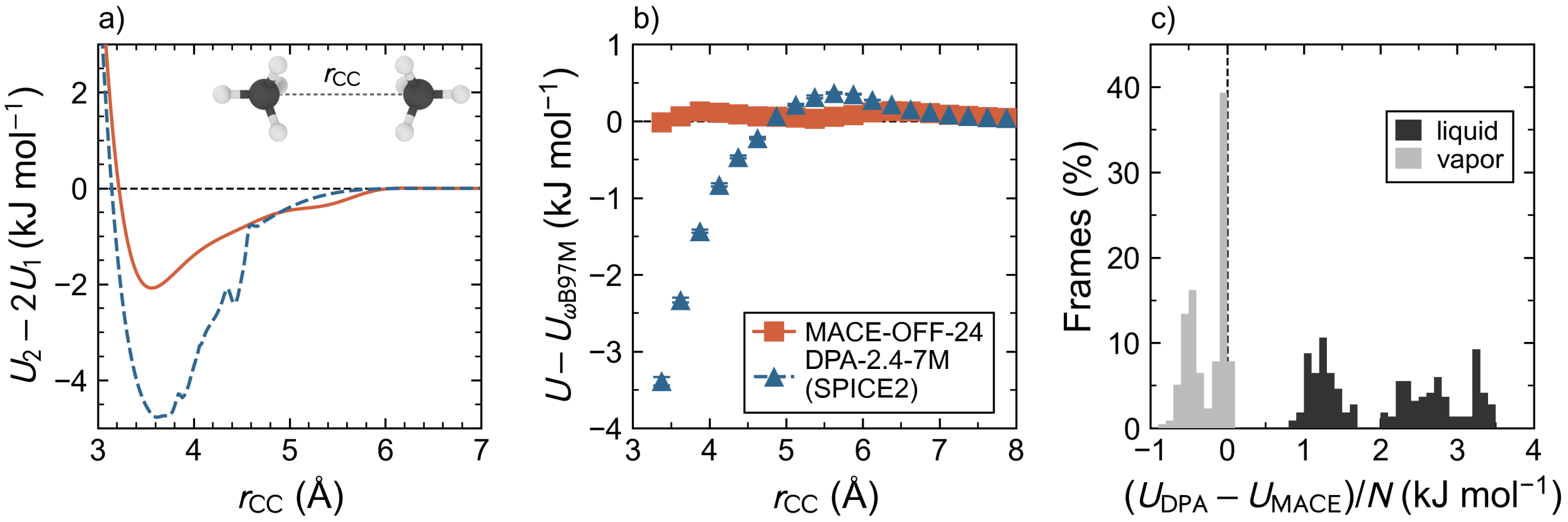

Figure 4: a) Dimer interaction energies as a function of C–C distance for face-face orientation of methane molecules b) Interaction energy error of both models relative to the training level ωB97M-D3(BJ) for 3315 methane dimers from DES370K,[63] averaged in C–C bin distance of 0.25 Å. c) Distribution of the per-frame difference in intermolecular energy per molecule between the two models, evaluated on identical liquid and vapor configurations taken from the VLE simulations.

In summary, while both models were trained to reproduce the same target level of theory (ωB97M-D3(BJ)) and have similar single molecule relaxed structures (Table 1), their VLE behaviors are completely different. We tentatively attribute this observation to weaker cohesion in the liquid phase and stronger interactions in the vapor phase by DPA-2.4-7M (SPICE2), and unexpected extraneous minima in the fitted potential-energy surface, which may be due to the inclusion of a larger chemical space in its training set.

### *Water VLE*

Water presents a stringent test of the accuracy of interatomic potentials because its anomalous properties arise from a delicate balance among hydrogen bonding, polarization, and dispersion. A large number of force fields have been developed,[64] and MLIPs have recently been tested to predict the VLE and other anomalous behavior of water.[65,66] Figure 5 compares the vapor–liquid equilibria of water computed using GEMC simulations with MACE-OFF-24 and DPA-2.4-7M (H2O_PD head) against experimental data. Table 3 lists the fitted critical properties of both models with experimental values. MACE-OFF-24 predicts $T_C$ = 629.9 K and $\rho_C$ = 0.394 g $cm^{-3}$, 17 K too low and 22% too dense compared with experiments. Both the liquid and vapor branches are denser than experiments: the liquid density by about 4% and the vapor-density error grows with temperature from about 6% at $T$ = 350 K to 110% at $T$ = 600 K. Correspondingly, the saturation vapor pressures are overpredicted across the temperature range, although the critical pressure fortuitously agrees with experiment within statistical uncertainty. In contrast, DPA-2.4-7M predicts $T_C$ = 715.2 K, 68 K above experiment, and its coexistence curve is overall shifted to higher temperatures. The vapor pressures are thus underpredicted, but the higher $T_C$ results in the critical pressure being overestimated by about 33%. The SCAN functional is known to overbind hydrogen bonds,[67] which stabilizes the liquid phase up to higher temperatures. As mentioned in Introduction, Sanchez-Burgos et al. performed direct coexistence MD simulations of water VLE using a single-task model trained on the same dataset and similarly observed a large offset of 40 K in temperature,[25] which was attributed to the H2O_PD training set including only liquid and solid configurations. Another study from the same group included isolated clusters to the training data and found that the vapor densities were still underpredicted until explicit long-range interactions were separately accounted for using classical force field.[68] On the other hand, using a DeepMD model trained on the MB-pol water potential, Zhai et al. observed that including vapor-phase configurations indeed moved the critical point closer to the experimental value, although the liquid-phase description was degraded.[69]

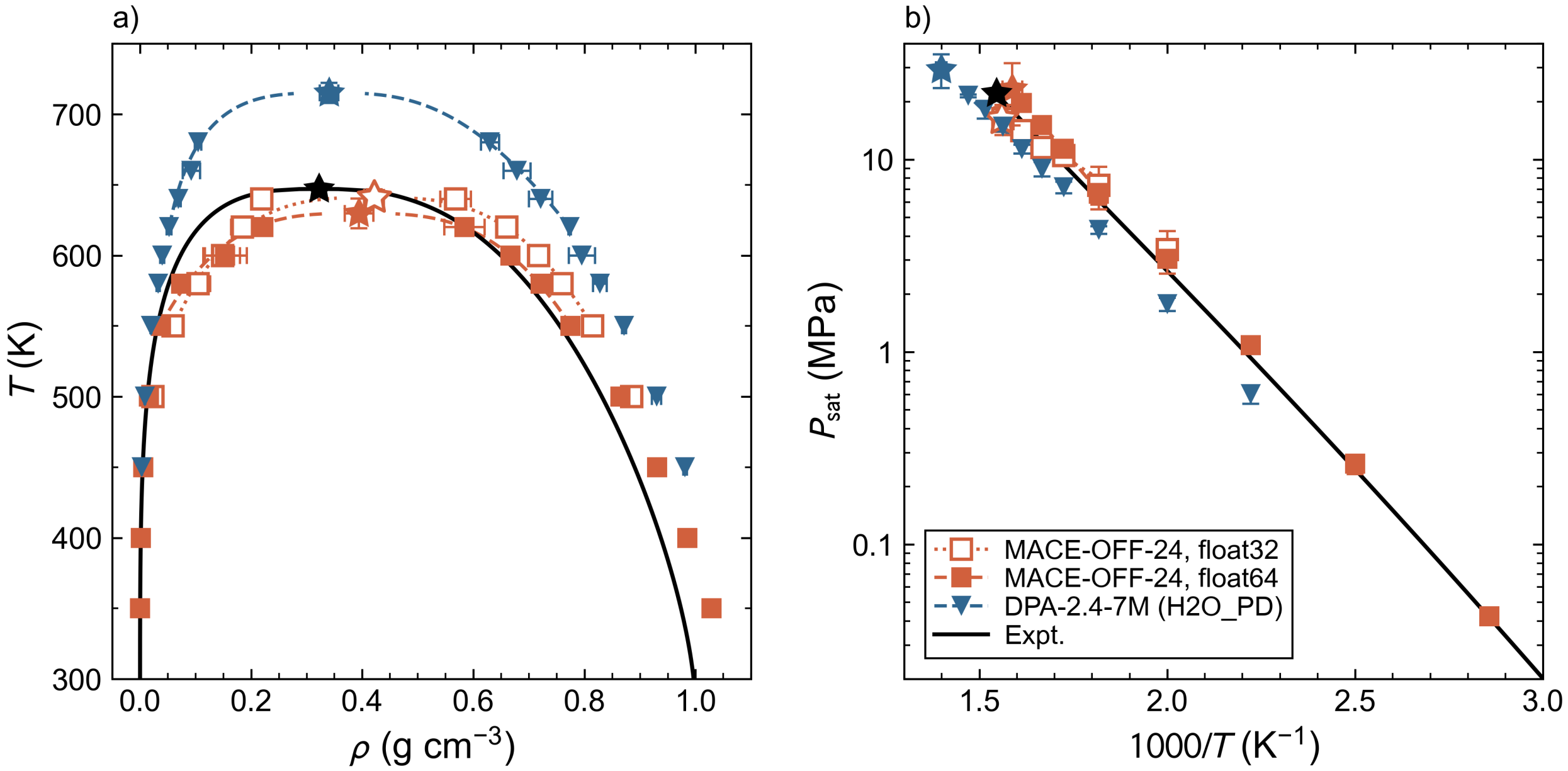

Figure 5: Vapor–liquid equilibria of water computed using GEMC simulations with MACE-OFF-24 float32 (open squares), MACE-OFF-24 float64 (filled squares) and DPA-2.4-7M (H2O_PD head; down triangles) compared with experimental data from NIST (black solid lines). (a) Vapor–liquid coexistence curves and (b) Clausius–Clapeyron plots of saturated vapor pressure as a function of inverse temperature. Dashed lines are fits to the scaling law and the law of rectilinear diameters and stars represent the critical points.

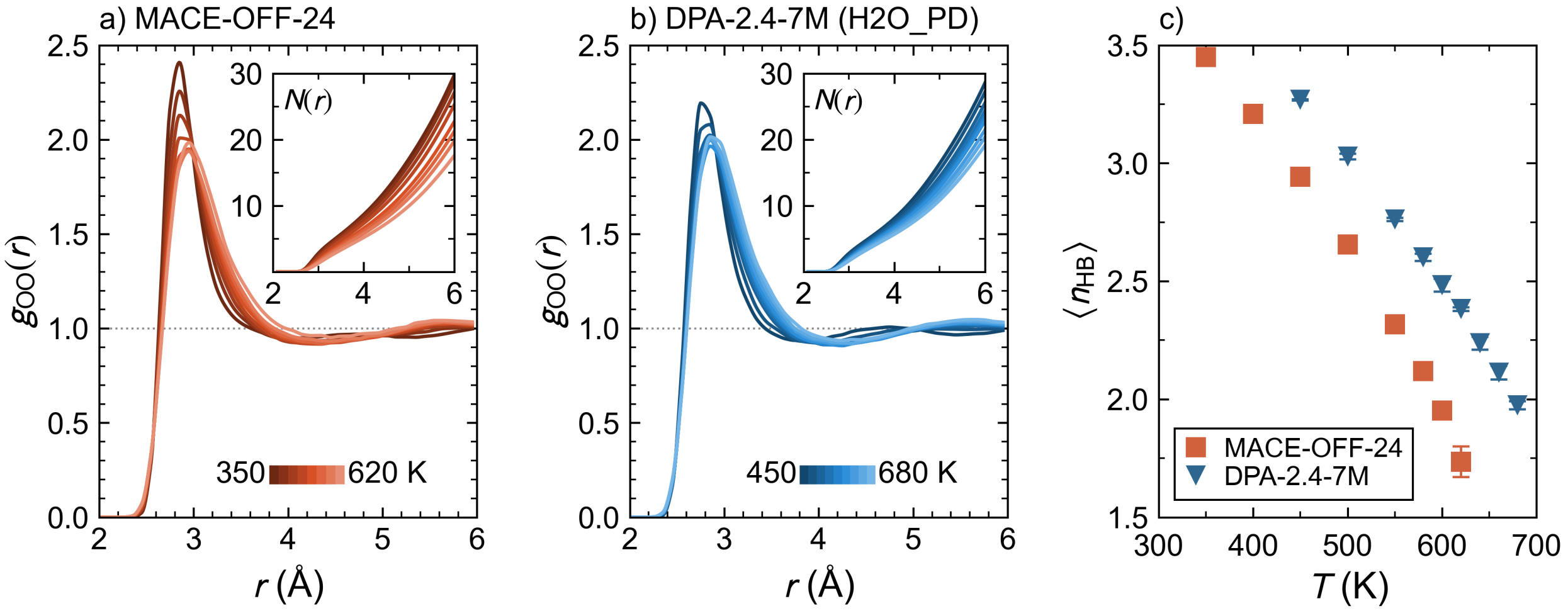

Figure 6: Liquid structure of water. (a) and (b) O–O RDFs for MACE-OFF-24 and DPA-2.4-7M (H2O_PD), respectively. The insets show the corresponding number integrals. (c) Average number of hydrogen bonds per molecule, $<n_HB>$, as a function of temperature.

To further characterize the liquid structure and hydrogen bonding, Figure 6 shows the O–O RDFs, their number integrals, and the average number of hydrogen bonds per molecule (additional RDFs, dimer and trimer interaction energies, and second virial coefficients can be found in Figures S3 and S4). Hydrogen bonds were identified using a geometric criterion: an H⋯O distance below 2.5 Å and an O–H⋯O angle above 130°. Both models show a first peak at 2.75–2.95 Å with a height of about 2.0, which decreases slightly with temperature. The average number of hydrogen bonds per molecule decreases with temperature in both models, with DPA-2.4-7M forming more hydrogen bonds than MACE-OFF-24, consistent with its higher critical temperature. However, if compared at similar relative temperatures (i.e., by dividing their respective critical temperatures), the number of hydrogen bonds in Figure 6c largely collapses into a master curve (Figure S5).

Table 3: Critical properties of methane and water estimated for MACE-OFF-24 and DPA-2.4-7M using Equations 3–5.

| | $T_C$ (K) | $\rho_C$ (g cm$^{-3}$) | $P_C$ (MPa) |
|---|---|---|---|
| Methane | | | |
| MACE-OFF-24 | 185.9 ± 2.5 | 0.202 ± 0.007 | 5.7 ± 1.3 |
| DPA-2.4-7M (SPICE2) | 93.3 ± 1.1 | 0.146 ± 0.010 | 0.52 ± 0.19 |
| Experiment | 190.56 | 0.1627 | 4.599 |
| Water | | | |
| MACE-OFF-24 | 630 ± 11 | 0.394 ± 0.026 | 23 ± 8 |
| DPA-2.4-7M (H2O_PD) | 715 ± 7 | 0.340 ± 0.017 | 29 ± 6 |
| Experiment | 647.1 | 0.322 | 22.06 |

## *Water Adsorption in MFI*

Figure 7 shows the water adsorption isotherms in the all-silica MFI zeolite computed using GCMC simulations with MACE-MH-1 (r2scan and omat_pbe) and DPA-2.4-7M (OMAT24). All-silica MFI is hydrophobic and undergoes a sharp pore filling at pressures above the saturation vapor pressure of water ($p_{sat}$ = 3537 Pa at $T$ = 300 K, which corresponds to a fugacity $f_{sat}$ = 3531 Pa).[58,70] Using an MFI sample that contains minimal defects made via the fluoride route, Trzpit et al. found that substantial water uptake requires a compressed liquid at external pressures exceeding 100 MPa, which corresponds to a fugacity of 7.2 kPa.[71] The position of the pore-filling transition depends sensitively on the balance between water–water and water–zeolite interactions, and therefore even small errors in the potential energy surface can shift the whole isotherm, presenting this system as a stringent benchmark for MLIP accuracy. Without dispersion corrections, the PBE-trained MACE-MH-1 (omat_pbe) and DPA-2.4-7M (OMAT24) models fill MFI at $f$ = 0.2–1 MPa, whereas the experimental pore filling occurs at 6.6–7.2 kPa. MACE-MH-1 with the omat_pbe head predicts a saturation loading of 36 molecules per unit cell (molecules/uc), closest to the experimental value of 37 molecules/uc. In contrast, DPA-2.4-7M with the OMAT24 head, trained at the same level of theory on a similar dataset, saturates at 48 molecules/uc. Meanwhile, MACE-MH-1 with the r2scan head predicts a pore-filling fugacity closest to experiment, at 2–5 kPa, due to its stabilization of the condensed phases as similarly observed for the water VLE, but its saturation loading of 57 molecules/uc is about 1.5 times the experimental value. Adding D3(BJ) corrections shifts all simulated isotherms to lower fugacity, by three orders of magnitude for the PBE-trained heads and by two for the r2scan head relative to the bare models. The dispersive corrections also raise the saturation loading of MACE-MH-1 (omat_pbe) and DPA-2.4-7M (OMAT24) to about 56 molecules/uc, whereas MACE-MH-1 (r2scan) remains at that value. Dispersive interactions therefore have a significant impact over the uptake fugacity and saturation loading, but none of the tested MLIPs capture the water isotherm as accurately as a classical force field such as TraPPE-zeo.

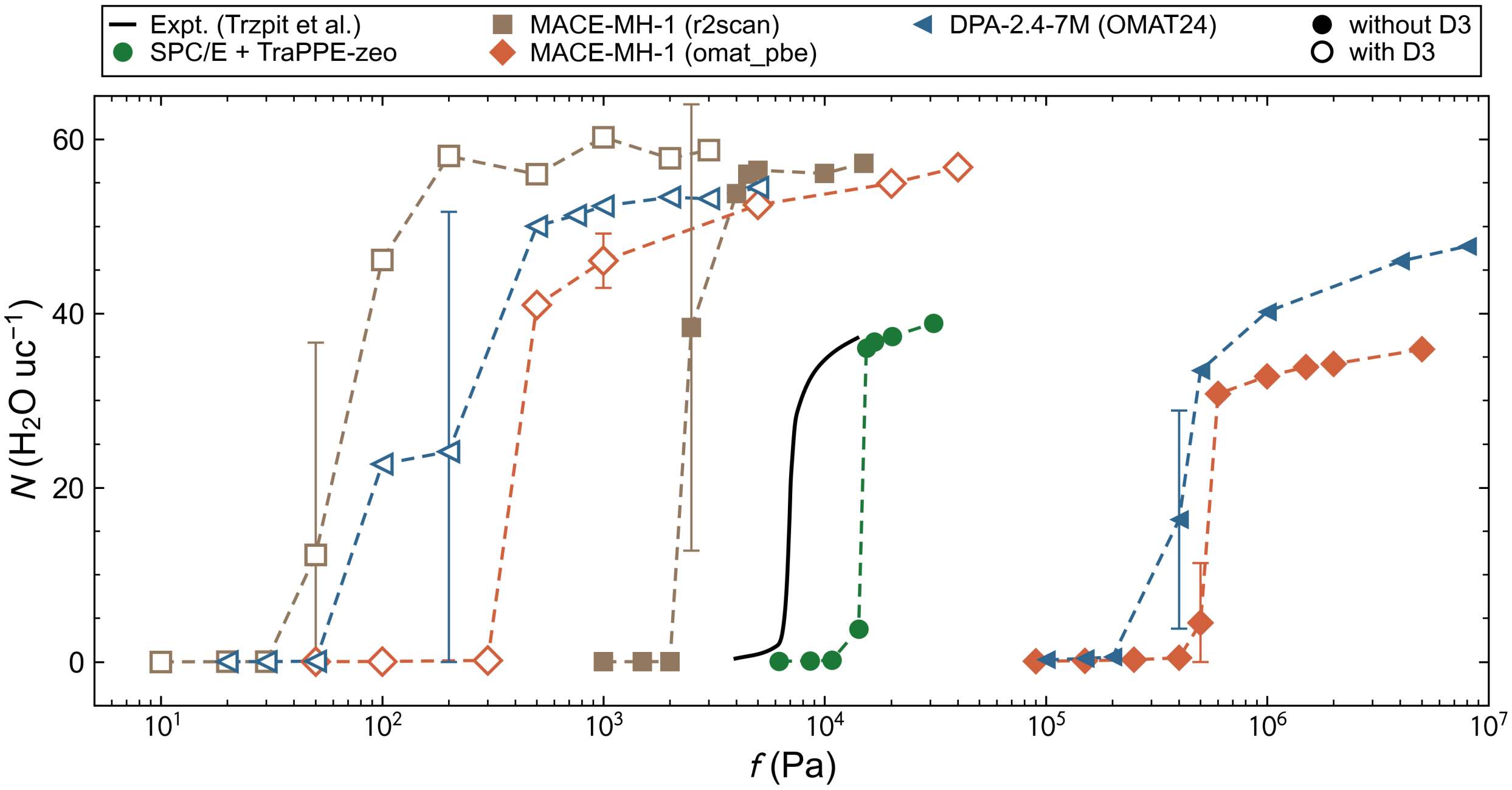

Figure 7: Water adsorption isotherms in a flexible, all-silica MFI zeolite at $T$ = 300 K simulated using GCMC with the r2scan (squares) and omat_pbe (diamonds) heads of MACE-MH-1 and the OMAT24 head of DPA-2.4-7M (left triangles), compared to experimental data of Trzpit et al.[72] (solid line) and force field based simulations using SPC/E and TraPPE-zeo (circles). The empty and filled symbols represent the potentials with and without the DFT-D3(BJ) corrections. Symbols are the mean over four independent runs and error bars show the largest standard deviation. For most models, the largest error is found at the pore-filling step, which resembles a phase transition and the independent simulations can end in different states (empty or filled).

However, MLIPs allow for the framework flexibility to be accounted for in the GCMC simulations, which is a significant challenge for classical force fields (in addition to reactive adsorption). Figure 8 shows the distribution of Si–O bond lengths, O–Si–O and Si–O–Si angles at saturation loading for models without D3 corrections together with experimental crystal structure of all-silica MFI (similar distributions for other loadings can be found in Figure S6). All three models keep the framework intact, i.e. every Si–O bond is retained and O–Si–O angles stay at the tetrahedral value of the crystal. The Si–O bond length is larger by about 0.03-0.04 Å and Si–O–Si angle is smaller by 0.09-0.14 rad in the studied models relative to the crystal structure. The OMat heads of MACE-MH-1 and DPA-2.4-7M show nearly identical distributions while MACE-MH-1 with the r2scan head shows geometries closer to the crystal structure. This flexibility does require the MLIP to not only capture sorbate-framework interactions but also framework dynamics itself. In our earlier testing with the DPA-2.4-7M ODAC23 head, water close to the pore wall dissociated and reacted with the framework, resulting in the loss of tetrahedral connectivity of zeolite at a loading of about 36 molecules/uc (see Figure S7). This result might not be surprising as the ODAC23 dataset contains metal–organic frameworks (MOFs) and no zeolite specific data.[72]

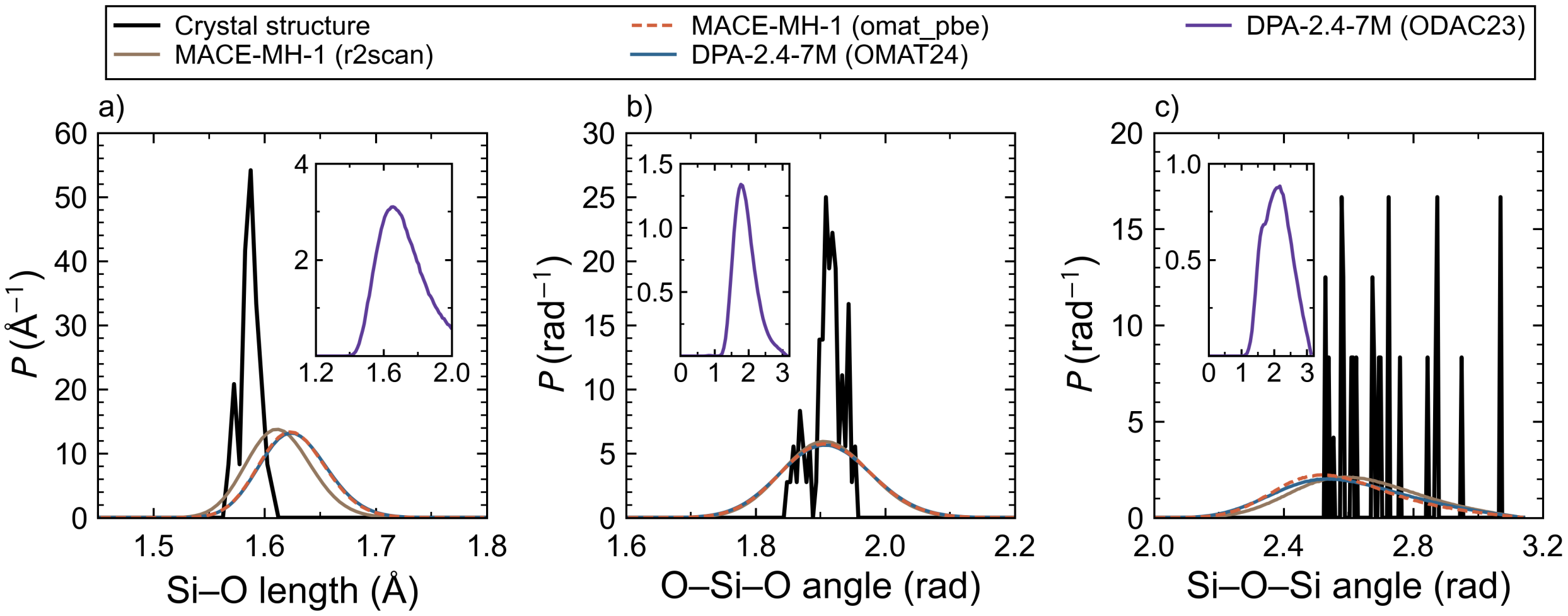

Figure 8: Probability densities of a) Si–O bond length, b) O–Si–O angle, and c) Si–O–Si angle of a flexible, all-silica MFI framework at $T = 300$ K and at their respective saturation loadings for different MLIPs without D3 corrections. Lines show MACE-MH-1 with the r2scan (brown) and omat_pbe (orange, dashed) heads and DPA-2.4-7M with the OMAT24 head (blue), and the experimental crystal structure (black).[60] An Si and an O atom closer than 2.0 Å are counted as bonded in every frame. The insets show the same quantities from the simulations using DPA-2.4-7M with the ODAC23 head (purple), during which Si–O bonds break at water loading of about 36 molecules/uc. Bin widths used are 0.005 Å and 0.005 rad in main panels and 0.01 Å and 0.05 rad in insets.

To investigate the local water structure in the zeolite, we computed water O–O RDFs at saturation loading and water hydrogen–framework oxygen RDFs. Figures 9a shows that at low loading (below 0.4 molecules/uc), none of the models exhibits a peak at $r < 3$ Å, indicating that water forms few or no hydrogen bonds with the framework. The zeolite pore thus presents a hydrophobic environment, and significant pore filling is expected to be driven by water–water interactions. The number integrals in Figure 9a’s inset show that water sits closer to the framework with DPA-2.4-7M (OMAT24) than with MACE-MH-1 (omat_pbe), which might explain the slightly earlier adsorption onset of DPA-2.4-7M. Figures 9b shows that near saturation loading, all models display a first O–O peak near 2.75 Å, close to that of bulk water (2.8 Å), but the peak heights of 7–10 are well above the bulk value of 2.57 at room temperature.[73] The broad second peak indicates confinement effects. Table 4 shows the water–water and water–framework hydrogen bonds per molecule at low loading and near saturation. At low loading, each water molecule forms less than one hydrogen bond, mostly with the framework oxygen. The number of water-water hydrogen bonds increases with loading across all the models and reaches three when the loading is nearly 60 molecules/uc. In contrast, the water–framework hydrogen bonds stay below 0.5 near saturation loading in each model. Water in the filled pores therefore bonds mainly to the other water molecules, suggesting that the strong sorbate-sorbate interactions are the driving force for adsorption into hydrophobic zeolites. Overall, the adsorption isotherms depend not only on the training level of theory but also on the model itself. For example, the OMAT24 head of DPA-2.4-7M and the omat_pbe head of MACE-MH-1 fill MFI in the same fugacity range, yet their saturation loadings differ substantially.

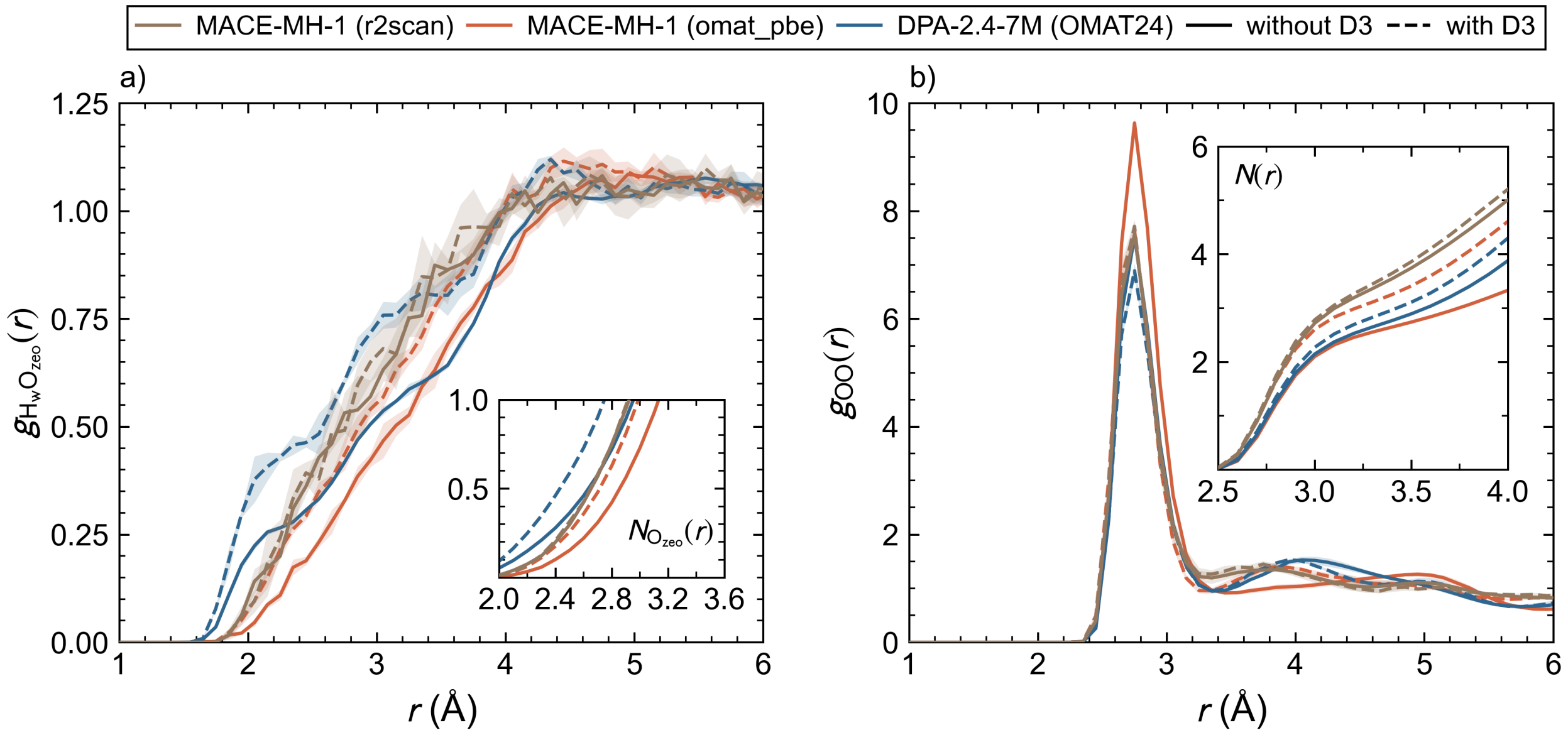

Figure 9: (a). Water hydrogen–framework oxygen RDFs at low loading (below 0.4 molecules/uc) (b) Water O–O RDFs at saturation loading in MFI. Insets show the corresponding number integrals. Dashed and solid lines show MLIPs with and without D3 corrections, respectively, for MACE-MH-1 with the r2scan (brown) and omat_pbe (orange) heads and DPA-2.4-7M with the OMAT24 head (blue).

Table 4: Average number of water–water and water–framework hydrogen bonds per water molecule in the all-silica MFI zeolite at low and near saturation loading ($T = 300$ K). Uncertainties are standard deviations from four independent simulations.

| MLIP | Low loading (0.03–0.38 molecules/uc) | | Near Saturation (36–59 molecules/uc) | |
|---|---|---|---|---|
| | water–water | water-framework | water–water | water-framework |
| MACE-MH-1 (r2scan) | 0.05 ± 0.01 | 0.42 ± 0.05 | 3.03 ± 0.02 | 0.29 ± 0.01 |
| MACE-MH-1 (r2scan+D3) | 0.02 ± 0.02 | 0.46 ± 0.09 | 3.04 ± 0.03 | 0.30 ± 0.00 |
| MACE-MH-1 (omat_pbe) | 0.06 ± 0.02 | 0.26 ± 0.00 | 2.44 ± 0.04 | 0.30 ± 0.00 |
| MACE-MH-1 (omat_pbe+D3) | 0.08 ± 0.05 | 0.42 ± 0.03 | 2.94 ± 0.06 | 0.34 ± 0.02 |
| DPA-2.4-7M (OMAT24) | 0.09 ± 0.01 | 0.60 ± 0.01 | 2.52 ± 0.02 | 0.47 ± 0.01 |
| DPA-2.4-7M (OMAT24+D3) | 0.04 ± 0.02 | 0.95 ± 0.04 | 2.68 ± 0.03 | 0.46 ± 0.01 |

## Conclusions

In this study, we used the presampling scheme to perform GEMC and GCMC simulations with MLIPs. Validation using mismatched classical force fields as the presampling and true potentials confirmed that our implementation introduces no bias and that the quality of the presampler affects only the sampling efficiency. The most significant advantage of presampling-based MC simulations, which use a classical force field as a surrogate to generate trial configurations, is that they can leverage advanced MC moves such as CBMC in MLIP-based MC simulations, thus enabling MC simulations of long-chain molecules or dense phases. Using this method, we computed the vapor-liquid coexistence curves and adsorption isotherms using the MACE-OFF-24, MACE-MH-1, and DPA-2.4-7M foundation models and compared the results with experimental data. None of the foundation MLIPs reproduces the experimental phase and adsorption equilibria to the same accuracy achievable with classical force fields,. with the predictions varying widely among the models. For methane, MACE-OFF-24 and DPA-2.4-7M (SPICE2) were trained at the same level of theory, yet their coexistence curves differ significantly with a difference in $T_{\mathrm{C}}$ by more than 90 K. We attribute this difference mainly to the unfavorable many-body interactions in the liquid phase with DPA-2.4-7M (SPICE2 head) relative to MACE-OFF-24. MACE-OFF-24, which predicts $T_{\mathrm{C}}$ close to experiment for both methane and water, overestimates both critical densities by more than 20%. As a point of comparison, classical force fields such as TraPPE-UA, TIP4P/2005, and SPC/E reproduce the critical temperature within 9 K, critical densities within 4%, and liquid densities within 4%.[62,64,74] For water adsorption in MFI, the omat_pbe head of MACE-MH-1 and the OMAT24 head of DPA-2.4-7M, trained at the same level of theory on similar datasets, predict different saturation loadings. Even the r2scan and omat_pbe heads of MACE-MH-1, which share the same architecture, fill the pores about two orders of magnitude apart in fugacity. These differences arise even though all models predict a similar local water structure and the same pore-filling mechanism. Adding the D3 corrections shifts the entire adsorption isotherm to a lower fugacity range, making each head behave like an entirely different model. Phase equilibria have long been a target in classical force field development, as they provide a very stringent test of accuracy. The large differences observed in this study show that MLIPs should also be benchmarked against equilibrium properties to assess their accuracy and transferability.

## Acknowledgements

This project was supported by the U.S. National Science Foundation (NSF) under Grant No. ACED 2435659 and used resources of the Advanced Cyberinfrastructure Coordination Ecosystem: Services & Support (ACCESS) through Allocations No. CHM250039 and CHM250051.

Supporting Information for

# Simulations of Vapor–Liquid and Adsorption Equilibria using Machine Learned Interatomic Potentials

Aditya Karande, Ping Yang, Peng Bai*

*Department of Chemical and Biomolecular Engineering,*
*University of Massachusetts Amherst Amherst, MA 01003, USA*

*** Corresponding author:** pengbai@umass.edu

# Additional figures and tables

## *Methane*

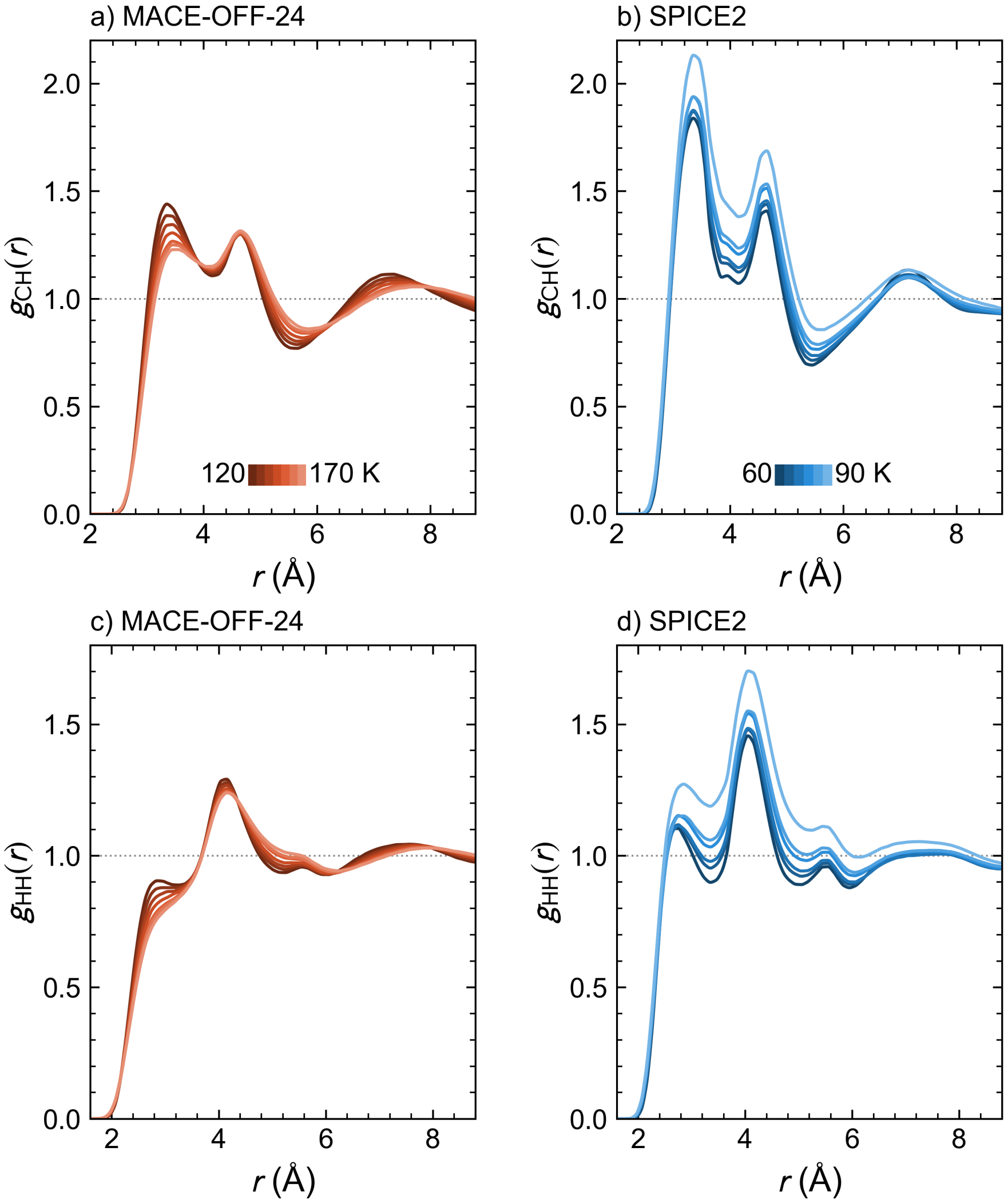

Figure S1: Liquid structure of methane. a) and b) show the C–H RDFs and c) and d) show the H–H RDFs for MACE-OFF-24 (120–170 K) and DPA-2.4-7M (60–90 K). The bin width used is 0.1 Å.

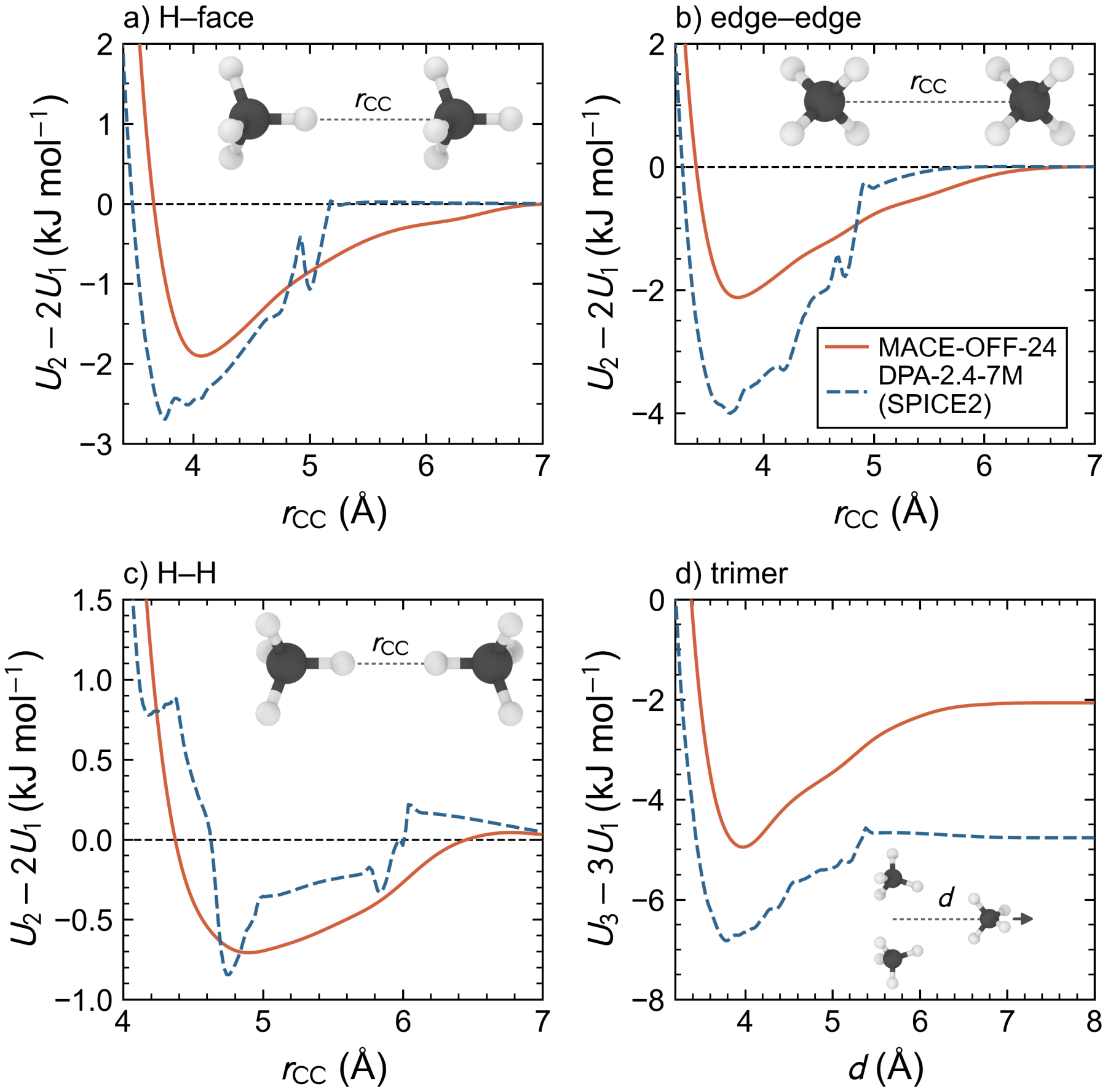

Figure S2: Dimer and trimer intermolecular energies calculated for MACE-OFF-24 (orange) and DPA-2.4-7M (SPICE2; blue). a)-c) Dimer energies as a function of C–C distance for three different orientations of methane molecules. d) Trimer energy of a three-molecule system in which two molecules are held fixed and the third is displaced along an axis through the midpoint of the fixed pair. DPA’s pair energies are rough and too attractive in most orientations, consistent with its more negative second virial coefficients ($B_2$) while the MACE-OFF pair energies are smooth and its $B_2$ values are only slightly higher than the experiments

<u>*Water:*</u>

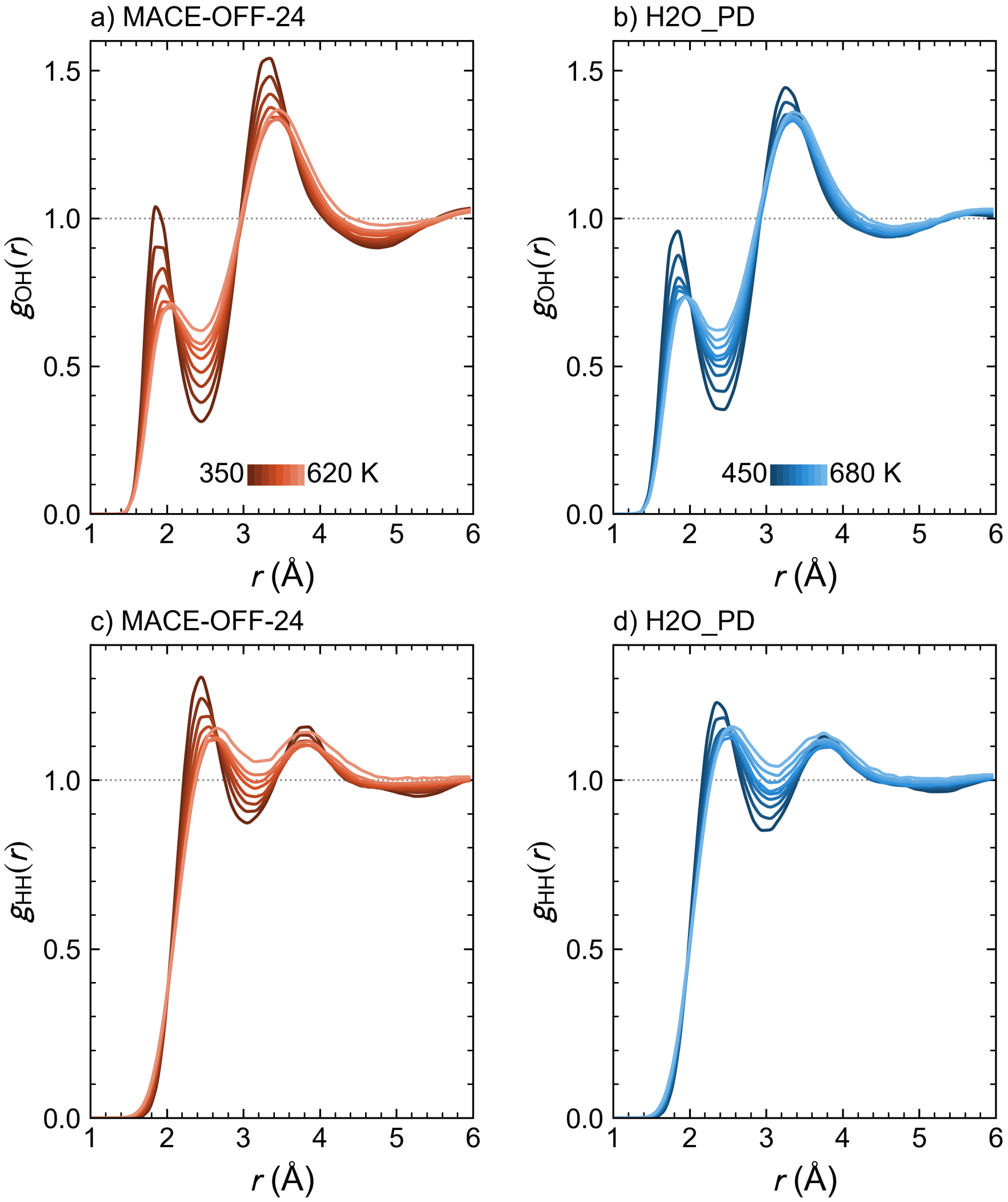

Figure S3: Liquid structure of water. a) and b) show the O–H RDFs and c) and d) show the H–H RDFs for MACE-OFF-24 (350–620 K) and DPA-2.4-7M H2O_PD head (450–680 K). The bin width used is 0.1 Å.

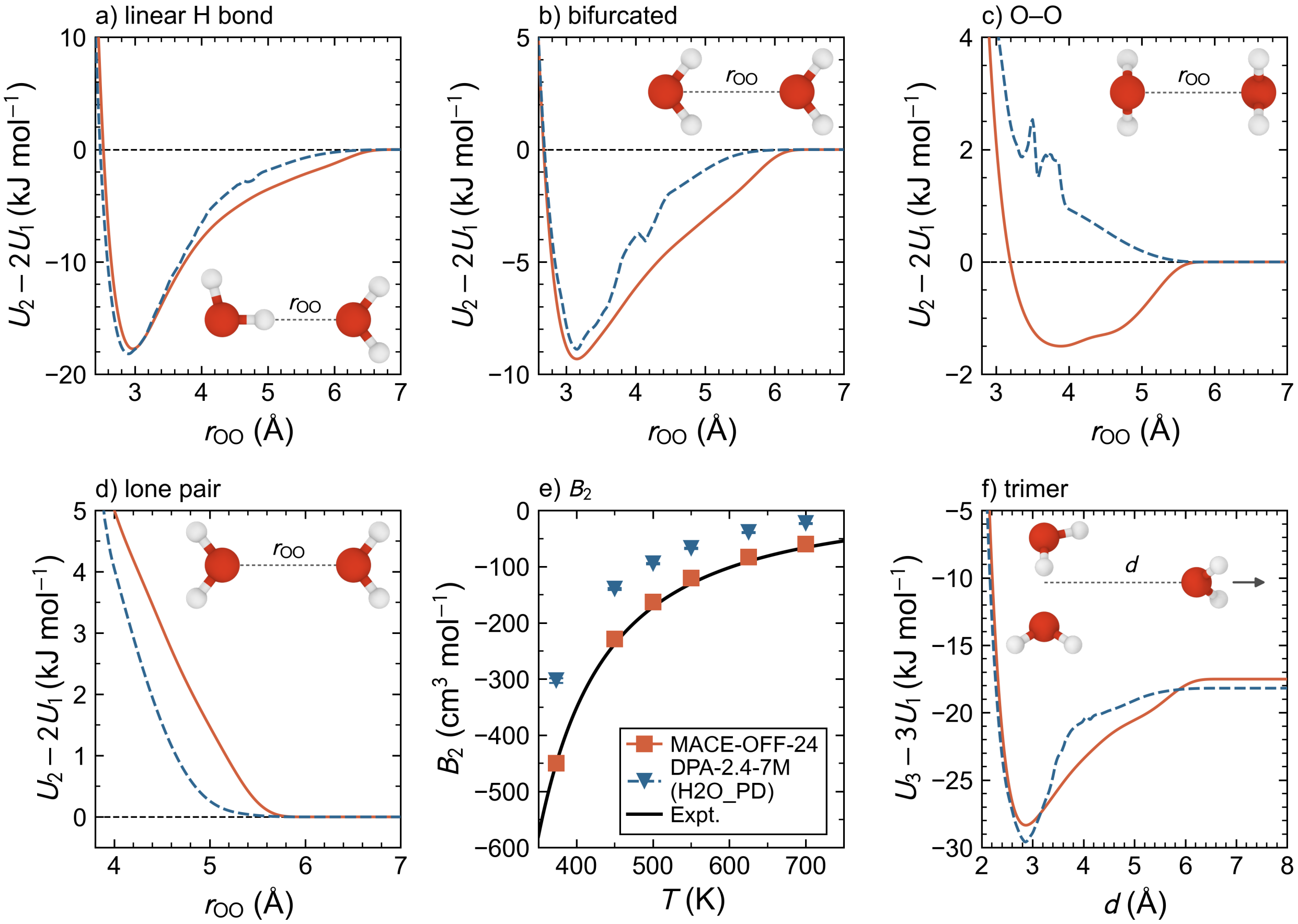

Figure S4: Dimer and trimer intermolecular energies and second virial coefficient (B2) calculated for MACE-OFF-24 (orange) and DPA-2.4-7M (H2O_PD; blue). a) – d) Dimer energies as a function of O–O distance for four different orientations of water molecules. e) Comparison of B2 values of both models against the experiments of Harvery and Lemmon.[3] f) Trimer energy of a three-molecule system in which two molecules are held fixed and the third is displaced along an axis through the midpoint of the fixed pair. Both the models have similar pair energies except in O–O orientation and DPA-2.4-7M(H2O_PD) is rougher and reaches zero attraction at shorter $r_{OO}$ distance compared to MACE-OFF-24. Although the less negative B2 values indicate weaker pair attractions, the DPA-2.4-7M(H2O_PD) model overestimates the critical temperature, suggesting more favorable many-body contributions in the liquid phase.

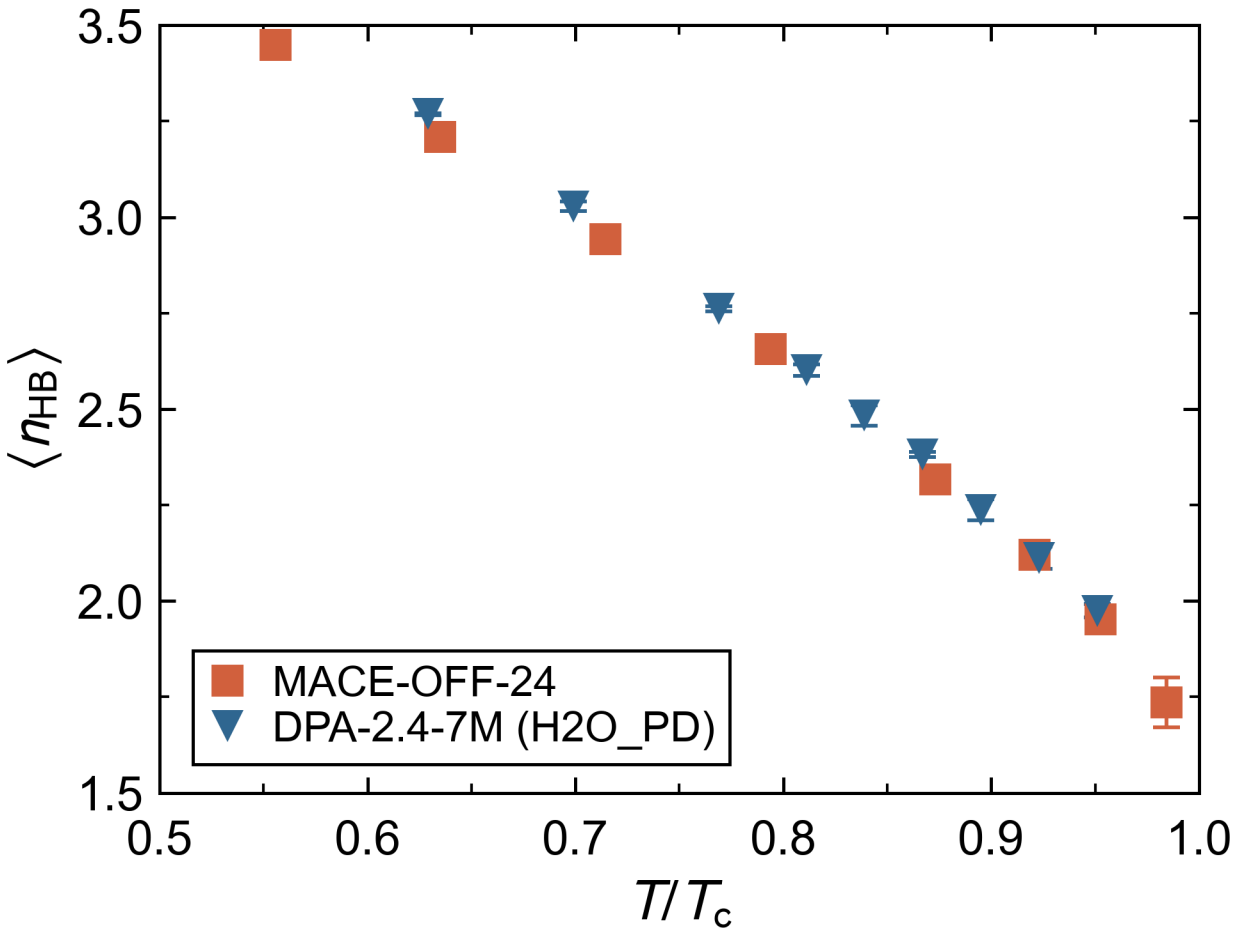

Figure S5: Average number of hydrogen bonds per molecule as a function of reduced temperature, $T/T_C$, where $T_C$ is the model-specific critical temperature. The two models show similar hydrogen bonding counts at the same reduced temperature.

<u>*Water in MFI:*</u>

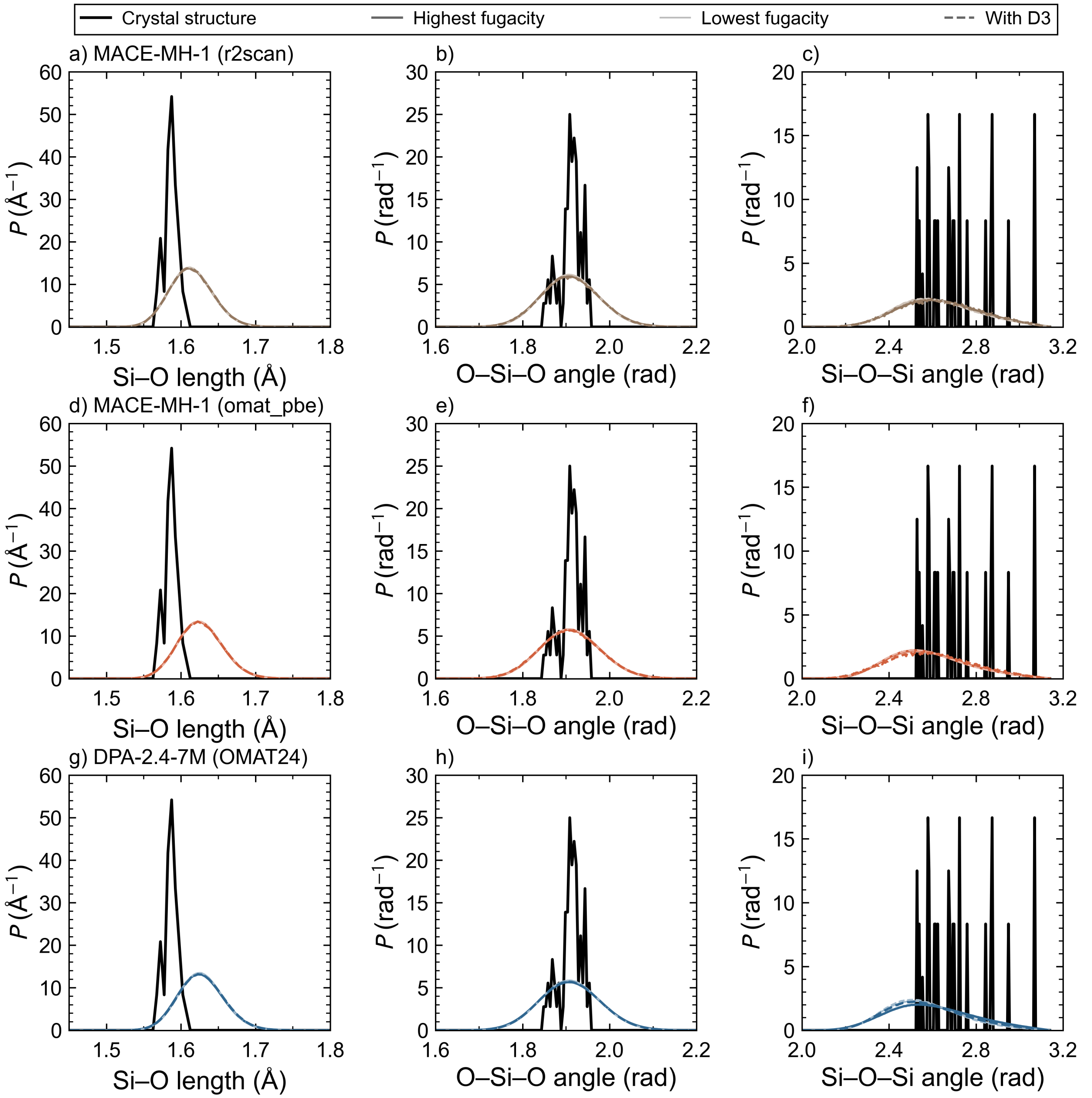

Figure S6: Probability densities of Si–O bond length (a, d, g), O–Si–O angle (b, e, h), and Si–O–Si angle (c, f, i) of a flexible, all-silica MFI framework at $T$ = 300 K and at their respective highest and lowest fugacity with and without D3 corrections for MLIPs. Lines show MACE-MH-1 with the r2scan (brown) and omat_pbe (orange) heads and DPA-2.4-7M with the OMAT24 head (blue), and the experimental crystal structure (black). As all the curves are indistinguishable, it suggests that the sorbate–sorbate or sorbate–framework interactions have no effect on zeolite flexibility dynamics.

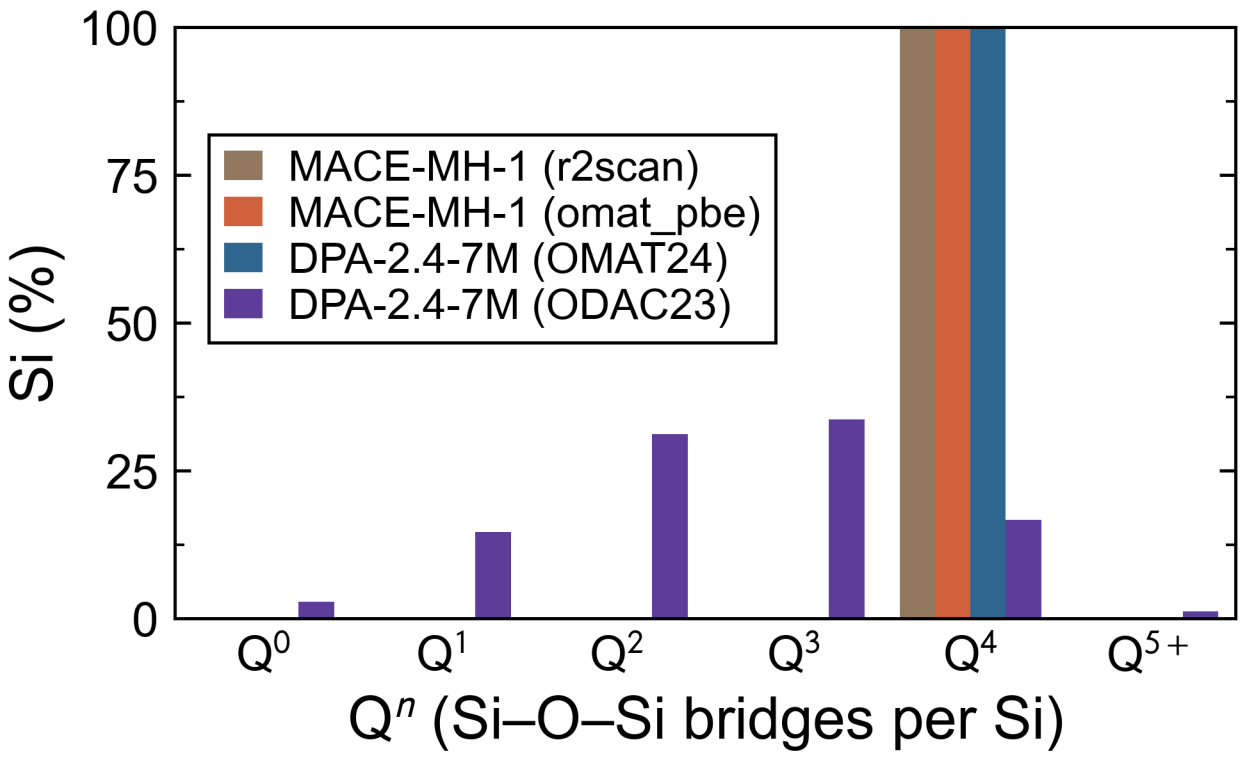

Figure S7: Fraction of Si atoms in each $Q^n$ environment (n = number of Si–O–Si bridges per Si and Si–O bond cutoff of 2 Å) at highest simulated fugacity for each model without D3. The MACE-MH-1 and DPA-2.4-7M (OMAT24) heads keep the framework intact, with every Si atom in $Q^4$, while with the ODAC23 head only about 17% of the Si atoms remain in $Q^4$.